\documentclass[submitting]{nst}

\usepackage{subfigure,dcolumn}
\usepackage[T2A,T1]{fontenc}
\usepackage[russian,english]{babel}

\usepackage{listings}
\begin{document}

\title{Shape evolution and coexistence in neutron-rich odd-$A$ rhodium isotopes}\thanks{Supported by the National Natural Science Foundation of China (No.12275369)}

\author{Guoyou Qin}
\affiliation{School of Physics and Astronomy, Sun Yat-sen University, Zhuhai 519082, China}
\affiliation{Guangdong Provincial Key Laboratory of Quantum Metrology and Sensing, Sun Yat-sen University, Zhuhai 519082, China}
\author{Changfeng Jiao}
\email[Corresponding author, ]{jiaochf@mail.sysu.edu.cn}
\affiliation{School of Physics and Astronomy, Sun Yat-sen University, Zhuhai 519082, China}
\affiliation{Guangdong Provincial Key Laboratory of Quantum Metrology and Sensing, Sun Yat-sen University, Zhuhai 519082, China}

\begin{abstract}
We investigate how core polarization links shape evolution and shape coexistence in odd-$A$ Rh isotopes from $^{107}$Rh to $^{121}$Rh. Configuration-constrained potential-energy surfaces for low-lying one-quasiproton states show that the $7/2^+$ ground state in $^{A}$Rh generally follows the shape of the even--even $^{A-1}$Ru core. The excitation energy of the low-lying $1/2^-$ isomeric state rises as the core becomes oblate-deformed, and more energy is required to polarize it towards prolate deformation. It falls as the the prolate-driving tendency of the $\pi1/2^-[301]$ orbital weakens, resulting in similar triaxial shapes for both the $7/2^+$ ground state and $1/2^-$ isomer. In $^{107-113}$Rh, a more strongly deformed triaxial intruder configuration may coexist with the 1-quasiproton configurations occupying the orbitals below the $Z = 50$ shell closure. A particularly rich spectrum of shape coexistence is predicted in $^{113}$Rh, where a nearly prolate and an oblate configuration of comparable $\beta_2$, together with a more strongly deformed triaxial configuration are found to coexist in the low-lying structure. This study provides a unified picture of shape evolution and coexistence in neutron-rich odd-$A$ Rh isotopes, highlighting the importance of the triaxial degree of freedom in determining the relative energies of competing one-quasiproton configurations.
\end{abstract}

\keywords{Shape evolution, shape coexistence, isomeric state, configuration-constrained potential energy surface, triaxial deformation.}

\maketitle
\nolinenumbers

\section{Introduction}

Neutron-rich nuclei near $A\approx100$ undergo significant changes in equilibrium shape~\cite{Garrett2022}. The onset of quadrupole deformation
near $N=60$ is abrupt in Sr and Zr isotopes~\cite{Clement2016,Togashi2016} but more gradual in Mo and
Ru nuclei~\cite{Maya2023}, in which prolate, oblate, and triaxial minima can be close in energy and separated by low barriers~\cite{Nomura2016,Abusara2017}. In the even--even
neighbors of Rh, triaxiality affects both the ground-state binding energy and the low-lying spectra. Global
macroscopic--microscopic calculations predict the largest gain
in binding energy from triaxial deformation near $^{108}$Ru~\cite{Moller2008}. From the odd-even staggering in the
quasi-$\gamma$ bands of Ru and Pd, Luo \textit{et al.}~\cite{Luo2013}
suggested that triaxiality is most pronounced in $^{112}$Ru and
$^{114}$Pd, both with $N=68$.

Even--even nuclei provide a clear view of these collective trends, but pairing and configuration mixing tend to obscure the underlying single-particle structure. Odd-mass neighbors probe it more directly.  The unpaired nucleon occupies a specific single-particle orbital, is blocked from the pairing field, and polarizes the core toward the shape favored by that orbital~\cite{Naza1990,Xu1999,Bucher2018}. In odd-proton nuclei near $A=110$, due to the shape-soft even--even core, the energy gain from triaxial deformation can depend sensitively on the blocked proton orbital, hence giving rise to several competing shapes. A systematic study of the shape evolution of low-lying one-quasiproton configurations can thus reveal how this orbital dependence affects their relative energies and the emergence of shape coexistence as neutrons are added. 

The odd-proton Rh ($Z=45$) isotopic chain lies between the $\gamma$-soft Ru and Pd nuclei~\cite{Esmaylzadeh2022,Wang2024}, and thus provides a sensitive probe of the core polarization induced by the unpaired proton. An interesting observation is the energy evolution of the low-lying $1/2^-$ isomeric states which have been systematically observed in Rh isotopes ~\cite{Kaffrell1986,Kaffrell1987,Lhersonneau1998,Blachot2010,Kurpeta2007}.The energetically highest $1/2^-$ state is tentatively assigned in $^{113}$Rh~\cite{Blachot2010,Kurpeta2007}, while the $1/2^-$ state in $^{115}$Rh is still missing~\cite{Rissanen2011}. More recently, Zhang \textit{et al.}~\cite{Zhang2026} assigned
$J^\pi=1/2^-$ to isomers in $^{117,119}$Rh, extending the systematics of competing negative- and positive-parity states beyond $N=70$. Note that the measured $1/2^-$ excitation energy exhibits a non-monotonic trend. Zhang \textit{et al.}~\cite{Zhang2026} found that triaxiality, particularly in the positive-parity configuration, strongly affects the spacing between the $1/2^-$ and $9/2^+$ states. However, their calculated configuration energy differences substantially exceed the measured spacings in the neutron-rich Rh isotopes. We therefore call for further investigation to determine whether the effect of nonaxial shape evolution is robust.

In addition, studies of the $\beta^-$ decay of $^{111}$Ru provided evidence for a low-lying intruder band in $^{111}$Rh~\cite{Rogowski1990,Lhersonneau1998}. Enhanced intraband $E2$ transitions and hindered $E2$ transitions to other low-lying states support the coexistence of strongly and weakly deformed structures~\cite{Lhersonneau1998}.
In $^{109}$Rh, the blocked Hartree--Fock--Bogoliubov calculations with the Gogny D1S interaction showed that the $1/2^+$ intruder configuration has a larger $\beta$ and a smaller $\gamma$ than the ground state (g.s.)~\cite{Bucher2018}, agreeing with the observation. Nonetheless, whether this coexistence of strongly deformed intruder states and weakly deformed g.s. configuration persists in odd-$A$ Rh isotopes around neutron midshell remains an open question.  
 
Long-lived low-lying isomeric states in deformed nuclei are commonly associated with the $K$-hindrance that suppresses direct electromagnetic decay~\cite{Kondev2015,WalkerPodolyak2020}, where the $K$ quantum number is the total angular-momentum projection onto the intrinsic symmetric axis. $K$ is conserved only at axial symmetry and is mixed by triaxiality~\cite{WalkerKondev2024}, while the low-lying structure of Rh isotopes is suggested to be triaxially deformed~\cite{Luo2004,Navin2017,Hagen2018}. In addition, if the blocked configurations favor different shapes, a shape change can further hinder decay by reducing the overlap of their intrinsic wave functions~\cite{Leoni2024}. The metastable low-lying 1-quasiparticle (qp) states may therefore arise from a contribution from shape mismatch, rather than from $K$ conservation alone. Whether the competing one-quasiproton configurations in odd-$A$ Rh isotopes stabilize distinct equilibrium minima remains unresolved.

In this work, we thoroughly investigate which low-lying one-quasiproton configurations favor distinct shapes at comparable energies in odd-A Rh isotopes. A change in the ground-state shape with neutron number may reflect a shift of the minimum for a given configuration or a reversal in
the energy ordering of two configurations. A standard adiabatic potential-energy surface follows the lowest configuration at each deformation. Near a single-particle level crossing, the blocked proton may change its orbital character, and the resulting surface joins different intrinsic configurations instead of describing a single bandhead~\cite{Dobaczewski2000}. We therefore use the configuration-constrained PES
method~\cite{Xu1998,Shi2010} to follow each blocked orbital diabatically, by tracking its average Nilsson quantum numbers. For each configuration, we minimize the energy with respect to $\beta_4$
at each point in the $(\beta_2,\gamma)$ plane. We trace the equilibrium deformations and excitation energies from near stability toward the neutron-rich end of the chain, comparing the calculated bandhead energies with available data. Finally, we examine the coexistence of low-lying configurations with different equilibrium shapes in $^{113}$Rh and analyzed the impact of different quasiparticle configurations on shape evolution in detail.

\section{Theoretical Framework}\label{sec:model}

We compute the configuration-constrained PES~\cite{Xu1998}, built on the
macroscopic--microscopic method. The energy at each deformation reads
\begin{equation}
  E(\beta_2,\gamma,\beta_4)=E_{\mathrm{LD}}+\delta E_{\mathrm{shell}}
  +\delta E_{\mathrm{pair}},
  \label{eq:macmic}
\end{equation}
with the liquid-drop term $E_{\mathrm{LD}}$~\cite{Myers1966,Myers1969}, the
Strutinsky shell correction $\delta E_{\mathrm{shell}}$~\cite{Strutinsky1967},
and the pairing correction $\delta E_{\mathrm{pair}}$ described below. The
single-particle levels that feed the two corrections come from a nonaxially deformed Woods--Saxon potential~\cite{Nazarewicz1985} with the ``universal'' parameter set~\cite{Dudek1981,Kahane1989} listed in Table~\ref{tab1}.
This set was optimized by fitting the single-particle energies in $^{208}$Pb including those corrected for nucleon–nucleus interactions
beyond the independent particle model, and the high-spin spectra of $^{212}$Rn and $^{204}$Pb~\cite{Dudek1981}. The universal parameter set has been tested by reproducing single-particle orderings and
equilibrium deformations over a wide mass range~\cite{Naza1990,Nazarewicz1985,NazTabor1992,Chai2018}. We keep it fixed for all investigated isotopes.

\begin{table}[!t]
\caption{\label{tab1}%
Parameters of the ``universal'' Woods--Saxon potential~\cite{Dudek1981,Kahane1989}:
central depth $V_0$, isospin-asymmetry parameter $\kappa$, diffuseness $a$,
radius parameter $r_0$, spin--orbit strength $\lambda$, and spin--orbit
radius $r_{0,\mathrm{so}}$.}
\begin{ruledtabular}
\begin{tabular}{lcccccc}
 & $V_0$ (MeV) & $\kappa$ & $a$ (fm) & $r_0$ (fm) & $\lambda$ & $r_{0,\mathrm{so}}$ (fm) \\
\colrule
Neutron & 49.6 & 0.86 & 0.70 & 1.347 & 35.0 & 1.31 \\
Proton  & 49.6 & 0.86 & 0.70 & 1.275 & 36.0 & 1.32 \\
\end{tabular}
\end{ruledtabular}
\end{table}

we used the Lipkin–Nogami (LN) version~\cite{Pradhan1973} of the Bardeen–Cooper–Schrieffer (BCS) method as
a particle-number projection approximation, incorporating
monopole pairing. The LN approximation is of particular importance here because blocking the orbital of the odd proton may push a BCS state toward a spurious pairing collapse, especially near closed shells~\cite{Bertsch2009}. We fix the pairing strength $G$ by the average-gap method~\cite{Moller1992,Moller1995}
and do not tune it to odd--even mass differences. This is because such tuning may introduce irregularities near magic numbers, where the odd-even mass staggering is not governed by pairing alone~\cite{Moller1992}. Therefore, a pairing strength $G$ is self-consistently determined for each isotope.

The defining feature of the method is that one single-particle configuration is kept fixed during minimization. The energy is evaluated on a $(\beta_2,\gamma)$ mesh, with $\beta_4$ minimized at each point. For an odd-$A$ nucleus the unpaired proton occupies a chosen orbital, which is blocked and tracked across the $(\beta_2,\gamma)$ plane. In axial shapes, this orbital carries definite angular-momentum projection $\Omega$; under triaxiality, $\Omega$ is no longer conserved, and orbitals of similar $|\Omega|$ may approach or cross. To track the specific orbital, we compare the expectation values of Nilsson numbers (i.e., $\langle N\rangle$, $\langle n_z\rangle$,
$\langle\Lambda\rangle$, and $\langle|\Omega|\rangle$) between neighboring mesh points. These vary smoothly with deformation and together provide a reliable fingerprint for the configuration~\cite{Xu1998,Dong2026}.

With the configuration fixed, the total energy is split into the deformation energy of the core and the configuration energy of the blocked proton. The unpaired proton polarizes the core, so the equilibrium shape of a configuration can differ markedly from that of the g.s., especially in the shape-soft nuclei of this region; the method captures this polarization self-consistently~\cite{Xu1999,Shi2010}. The g.s. is the blocked configuration of lowest energy, and the excitation energy of a configuration is the difference between its PES minimum and the g.s. minimum, which permits a direct comparison with measured band-head energies.

\section{Calculations and discussions}

The calculated excitation energies and equilibrium deformations are summarized in Table~\ref{tab2}. Each excitation energy compares the separately minimized 1-qp configuration with the g.s. minimum. Therefore, it includes the shape-changing effect. We retain the Nilsson numbers as labels to identify
the blocked orbitals, although they are asymptotic quantum numbers at non-spherical shapes. 

\begin{table*}[t]
\caption{Calculated excitation energies and equilibrium deformations of
one-quasiproton configurations in odd-$A$ Rh isotopes. Available experimental
excitation energies are also listed~\cite{Zhang2026,Blachot2008,Kumar2016,Blachot2009,Blachot2010}. Energies are in keV.
The triaxial deformation is mapped as
$\gamma_{\mathrm{s}}=\frac{1}{3}\arccos[\cos(3\gamma)]$,
with $0\leq\gamma_{\mathrm{s}}\leq60^{\circ}$.
Both $\gamma$ and $\gamma_{\mathrm{s}}$ are in degrees.}
\label{tab2}
\centering
\begingroup
\footnotesize
\setlength{\tabcolsep}{1.5pt}
\renewcommand{\arraystretch}{1.5}

\begin{tabular*}{\textwidth}
{@{\extracolsep{\fill}}lccrrrrr@{\hspace{12pt}}lccrrrrr@{}}
\toprule
Nucleus & $K^{\pi}$ & Configuration
& $E_{\mathrm{exp}}$ & $E_{\mathrm{cal}}$
& $\beta_2$ & $\beta_4$ & $\gamma_{\mathrm{s}}$
& Nucleus & $K^{\pi}$ & Configuration
& $E_{\mathrm{exp}}$ & $E_{\mathrm{cal}}$
& $\beta_2$ & $\beta_4$ & $\gamma_{\mathrm{s}}$ \\
\midrule

$^{107}$Rh & $7/2^{+}$ (g.s.) & $\pi7/2^{+}[413]$
& $0$ & $0$ & $0.249$ & $-0.006$ & $26$
& $^{113}$Rh & $7/2^{+}$ (g.s.) & $\pi7/2^{+}[413]$
& $0$ & $0$ & $0.229$ & $-0.039$ & $57$ \\

& $1/2^{-}$ & $\pi1/2^{-}[301]$
& $268$ & $338$ & $0.215$ & $0.010$ & $12$
& & $1/2^{+}$ & $\pi1/2^{+}[440]$
& & $197$ & $0.227$ & $-0.034$ & $59$ \\

& $7/2^{+}$ & $\pi7/2^{+}[404]$
& & $388$ & $0.268$ & $0.040$ & $16$
& & $5/2^{+}$ & $\pi5/2^{+}[422]$
& & $310$ & $0.224$ & $-0.033$ & $60$ \\

& $1/2^{+}$ & $\pi1/2^{+}[440]$
& & $533$ & $0.225$ & $-0.007$ & $60$
& & $1/2^{-}$ & $\pi1/2^{-}[301]$
& $666$\footnote{The spin-parity assignment is tentative~\cite{Kurpeta2007}.} & $957$ & $0.219$ & $-0.012$ & $1$ \\

& $5/2^{+}$ & $\pi5/2^{+}[422]$
& & $650$ & $0.221$ & $-0.007$ & $59$
& & $5/2^{-}$ & $\pi5/2^{-}[303]$
& & $1046$ & $0.285$ & $-0.015$ & $34$ \\

& $1/2^{+}$ & $\pi1/2^{+}[431]$
& & $670$ & $0.299$ & $0.022$ & $17$
& & $1/2^{+}$ & $\pi1/2^{+}[431]$
&  & $1315$ & $0.303$ & $-0.006$ & $22$ \\

& $5/2^{-}$ & $\pi5/2^{-}[303]$
& & $733$ & $0.289$ & $-0.003$ & $25$
& $^{115}$Rh & $7/2^{+}$ (g.s.) & $\pi7/2^{+}[413]$
& $0$ & $0$ & $0.225$ & $-0.044$ & $60$ \\

$^{109}$Rh & $7/2^{+}$ (g.s.) & $\pi7/2^{+}[413]$
& $0$ & $0$ & $0.259$ & $-0.009$ & $27$
& & $1/2^{+}$ & $\pi1/2^{+}[440]$
& & $197$ & $0.223$ & $-0.038$ & $60$ \\

& $7/2^{+}$ & $\pi7/2^{+}[404]$
&  & $88$ & $0.292$ & $0.006$ & $17$
& & $5/2^{+}$ & $\pi5/2^{+}[422]$
& & $317$ & $0.222$ & $-0.038$ & $60$ \\

& $1/2^{+}$ & $\pi1/2^{+}[440]$
& & $361$ & $0.225$ & $-0.017$ & $60$
& & $1/2^{-}$ & $\pi1/2^{-}[301]$
& & $1040$ & $0.203$ & $-0.015$ & $8$ \\

& $5/2^{+}$ & $\pi5/2^{+}[422]$
&  & $481$ & $0.222$ & $-0.017$ & $59$
& $^{117}$Rh & $7/2^{+}$ (g.s.) & $\pi7/2^{+}[413]$
& $0$ & $0$ & $0.217$ & $-0.043$ & $47$ \\

& $1/2^{-}$ & $\pi1/2^{-}[301]$
& $374$ & $492$ & $0.223$ & $0.005$ & $13$
& & $1/2^{+}$ & $\pi1/2^{+}[440]$
& & $246$ & $0.212$ & $-0.042$ & $60$ \\

& $1/2^{+}$ & $\pi1/2^{+}[431]$
& & $528$ & $0.309$ & $0.011$ & $19$
& & $5/2^{+}$ & $\pi5/2^{+}[422]$
& & $353$ & $0.210$ & $-0.040$ & $53$ \\

& $5/2^{-}$ & $\pi5/2^{-}[303]$
&  & $567$ & $0.306$ & $-0.003$ & $22$
& & $1/2^{-}$ & $\pi1/2^{-}[301]$
& $381$ & $638$ & $0.159$ & $-0.022$ & $36$ \\

$^{111}$Rh & $7/2^{+}$ (g.s.) & $\pi7/2^{+}[413]$
& $0$ & $0$ & $0.232$ & $-0.028$ & $48$
& $^{119}$Rh & $7/2^{+}$ (g.s.) & $\pi7/2^{+}[413]$
& $0$ & $0$ & $0.196$ & $-0.043$ & $41$ \\

& $1/2^{+}$ & $\pi1/2^{+}[440]$
& & $190$ & $0.225$ & $-0.026$ & $60$
& & $1/2^{+}$ & $\pi1/2^{+}[440]$
& & $297$ & $0.179$ & $-0.047$ & $60$ \\

& $7/2^{+}$ & $\pi7/2^{+}[404]$
& $632$ & $305$ & $0.294$ & $0.001$ & $17$
& & $1/2^{-}$ & $\pi1/2^{-}[301]$
& $261$ & $298$ & $0.149$ & $-0.025$ & $35$ \\

& $5/2^{+}$ & $\pi5/2^{+}[422]$
&  & $311$ & $0.223$ & $-0.026$ & $60$
& & $5/2^{+}$ & $\pi5/2^{+}[422]$
& & $330$ & $0.169$ & $-0.042$ & $50$ \\

& $1/2^{+}$ & $\pi1/2^{+}[431]$
& $440$ & $693$ & $0.302$ & $0.008$ & $21$
& $^{121}$Rh & $7/2^{+}$ (g.s.) & $\pi7/2^{+}[413]$
& & $0$ & $0.030$ & $-0.001$ & $54$ \\

& $5/2^{-}$ & $\pi5/2^{-}[303]$
& & $693$ & $0.306$ & $-0.012$ & $24$
& & $5/2^{+}$ & $\pi5/2^{+}[422]$
& & $11$ & $0.029$ & $-0.001$ & $59$ \\

& $1/2^{-}$ & $\pi1/2^{-}[301]$
& $493$ & $696$ & $0.223$ & $-0.003$ & $10$
& & $1/2^{+}$ & $\pi1/2^{+}[440]$
& & $31$ & $0.026$ & $0.001$ & $59$ \\

& & & & & & &
& & $1/2^{-}$ & $\pi1/2^{-}[301]$
& & $157$ & $0.130$ & $-0.026$ & $36$ \\

\bottomrule
\end{tabular*}

\endgroup
\end{table*}

To compare quadrupole shapes, we express the tabulated angles in the
principal-axis sector through
$$
\gamma_{\mathrm{s}}=\frac{1}{3}\arccos[\cos(3\gamma)],
\qquad 0\leq\gamma_{\mathrm{s}}\leq60^\circ.
$$
Here, $\gamma_{\mathrm{s}}=0$ and $60^\circ$ denote prolate and oblate
quadrupole shapes, respectively. This convention removes equivalent
permutations of the quadrupole principal axes without changing the labels used to track the blocked orbitals. For example, $\gamma=-84^\circ$
corresponds to $\gamma_{\mathrm{s}}=36^\circ$. When $\beta_2$ approaches zero, the triaxial angle alone ceases to distinguish appreciably different shapes.

\subsection{Shape evolution in odd-$A$ Rh isotopes}

The g.s. of neutron-rich odd-$A$ Rh isotopes have been assigned to $I^{\pi} = 7/2^+$ from previous studies~\cite{Blachot2008,Kumar2016,Blachot2009,Blachot2010,Blachot2012,ENSDF,Symochko2009}, dominated by a $\pi 1g_{9/2}$ configuration~\cite{Bucher2018,Luo2004}. In particular, low-lying $I^{\pi}=1/2^-$ isomeric states have been observed systematically in $^{105-113}$Rh and $^{117,119}$Rh. Note that the hindered $\gamma$ transitions between isomeric states and g.s. can be characterized as a signature of shape coexistence~\cite{Bucher2018,Lhersonneau1998,HeydePhysRep1983}. The energy variations of isomeric states act as an important probe of shape evolution associated with spherical and deformed shell gaps. The equilibrium deformation and energy of the $1/2^-$ isomeric state are therefore essential for investigating the shape evolution of neutron-rich odd-$A$ Rh nuclei.

\begin{figure}
    \centering
    \includegraphics[width=1\linewidth]{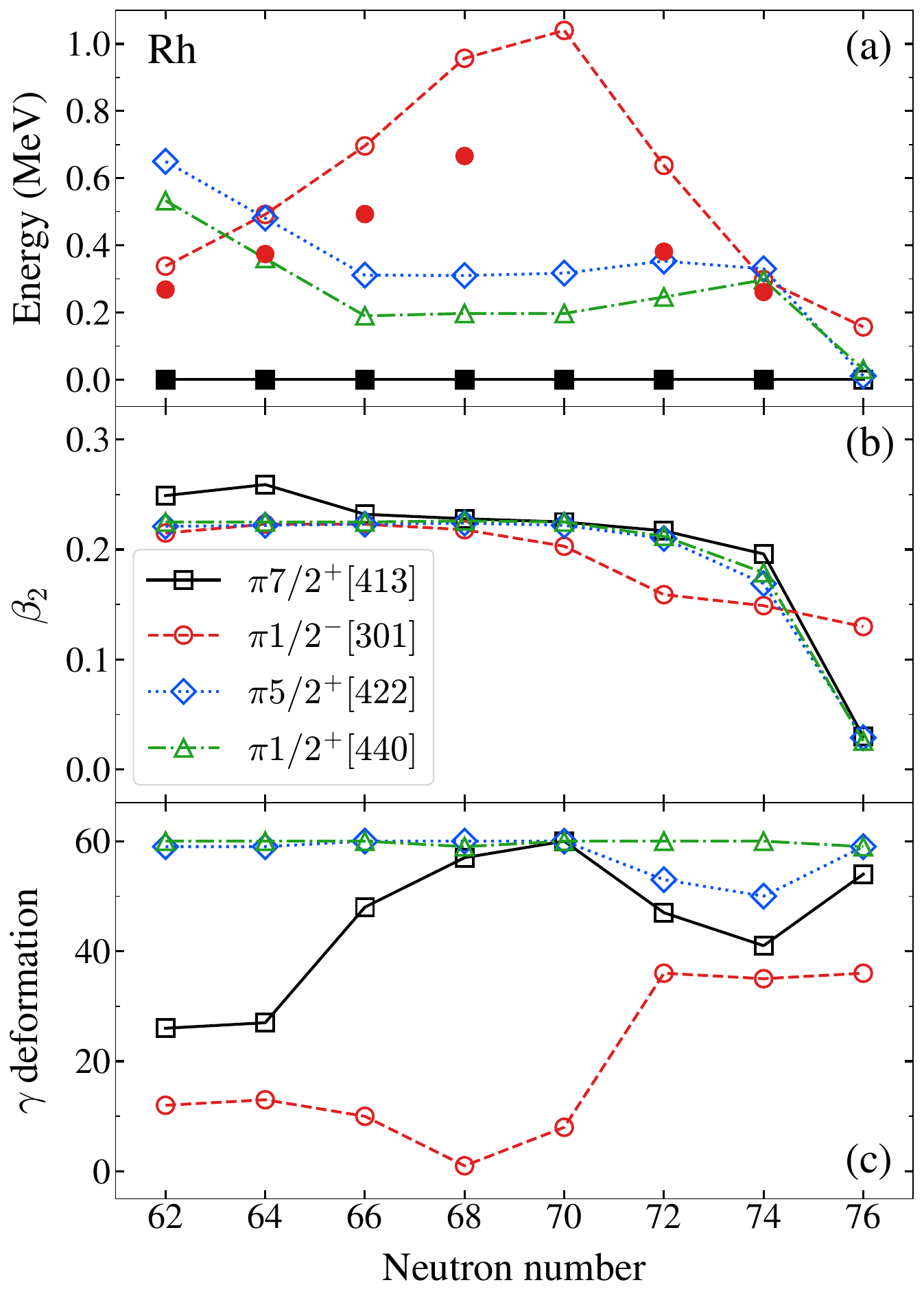}
    \caption{(Color online) Calculated (a) excitation energies, (b) $\beta_2$ and (c) $\gamma$ deformations for the g.s. and low-lying 1-qp states for odd-$A$ Rh nuclei, indicated by the hollow symbols. The filled symbols denote the experimental energies for the $1/2^-$ isomeric states~\cite{Zhang2026,Blachot2008,Kumar2016,Blachot2009,Blachot2010}.
    \label{fig1}}
\end{figure}

As shown in Fig.~\ref{fig1}, our calculation associates the ground states of all investigated Rh nuclei with the $I^{\pi}=K^{\pi} = 7/2^+$, $\pi7/2^+[413]$ configuration, which is in accord with the previous studies~\cite{Luo2004,Navin2017,Kurpeta2007}. The deformation of the $\pi7/2^+[413]$ states presents a substantial change in the non-axial degree of freedom before it becomes small when approaching $N=82$ shell closure. Between $^{107}$Rh and $^{115}$Rh, the axial quadrupole deformation $\beta_2$ remains in the interval $0.225-0.259$, while the
$\gamma_{\mathrm{s}}$ changes from $26^\circ$ and $27^\circ$ in
$^{107,109}$Rh to $48^\circ$ in $^{111}$Rh and about $60^\circ$ in
$^{113,115}$Rh. The g.s. shape thus evolves from triaxial to oblate  over $N=62-70$. The equilibrium deformations of the $\pi7/2^+[413]$ minima become triaxial again in $^{117,119}$Rh, with $\gamma =47^\circ$ and $41^\circ$, while $\beta_2$ decreases to 0.217 and 0.196. Therefore, we propose a shape transition from triaxiality to oblate deformation and back to triaxiality rather than a monotonic decrease in axial deformation for the g.s. along the odd-$A$ Rh isotopic chain.

The calculated excitation energies of the $\pi1/2^{-}[301]$ configuration agree reasonably well with the experimental data~\cite{Zhang2026,Blachot2008,Kumar2016,Blachot2009,Blachot2010}. It is of particular interest that the energies of the observed $I^{\pi}=1/2-$ isomeric states gradually increase from $^{107}$Rh to $^{113}$Rh, but decrease significantly in $^{117,119}$Rh, which is well reproduced by the configuration-constrained PES calculation. The calculated excitation energy reaches a maximum of 1040~keV in $^{115}$Rh. In a study of the $\beta$ decay of $^{115}$Ru, Rissanen et al.~\cite{Rissanen2011} discussed three levels at 1010.7, 1117.6, and 1258.8~keV with $\log ft$ values
consistent with first-forbidden $\beta$ decay, but
assigned negative parity to none of them. The location of the $\pi1/2^-[301]$ state in $^{115}$Rh thus remains uncertain. This non-monotonic variation for a one-(quasi)proton state along the Rh isotopic chain may be directly associated with the shape evolution. We find that the axial deformation $\beta_2$ of the $\pi7/2^{+}[413]$ and $\pi1/2^{-}[301]$ states decreases very mildly before approaching $N=76$. Therefore, axial deformation alone is not capable of interpreting the non-monotonic energy trend of $1/2^-$ isomers. Instead, the shape of the $\pi1/2^{-}[301]$ states is nearly prolate over $N=62-70$, but suddenly changes to non-axially deformed with $\gamma_{\mathrm{s}}\approx 35^{\circ}$ in $^{117,119}$Rh. 
A recent blocked Gogny-HFB
calculation for $^{109}$Rh gave $\gamma=14^\circ$ for the
$1/2^{-}$ configuration and $26^\circ$ for the g.s.~\cite{Bucher2018}, which agrees well with our results. Therefore, the remarkable rise of the $I^{\pi}= 1/2^-$ isomers in $^{111-115}$Rh is mainly due to the fact that the g.s. evolves from a triaxial shape to an oblate shape, while the $\pi1/2^-[301]$ state maintains a prolate shape. The fall of the $1/2^-$ isomeric states in $^{117,119}$Rh can be associated with the triaxial deformation for both the $\pi7/2^+[413]$ g.s. and the $\pi1/2^-[301]$ states in these two nuclei. 

\begin{figure}
    \centering
    \includegraphics[width=1\linewidth]{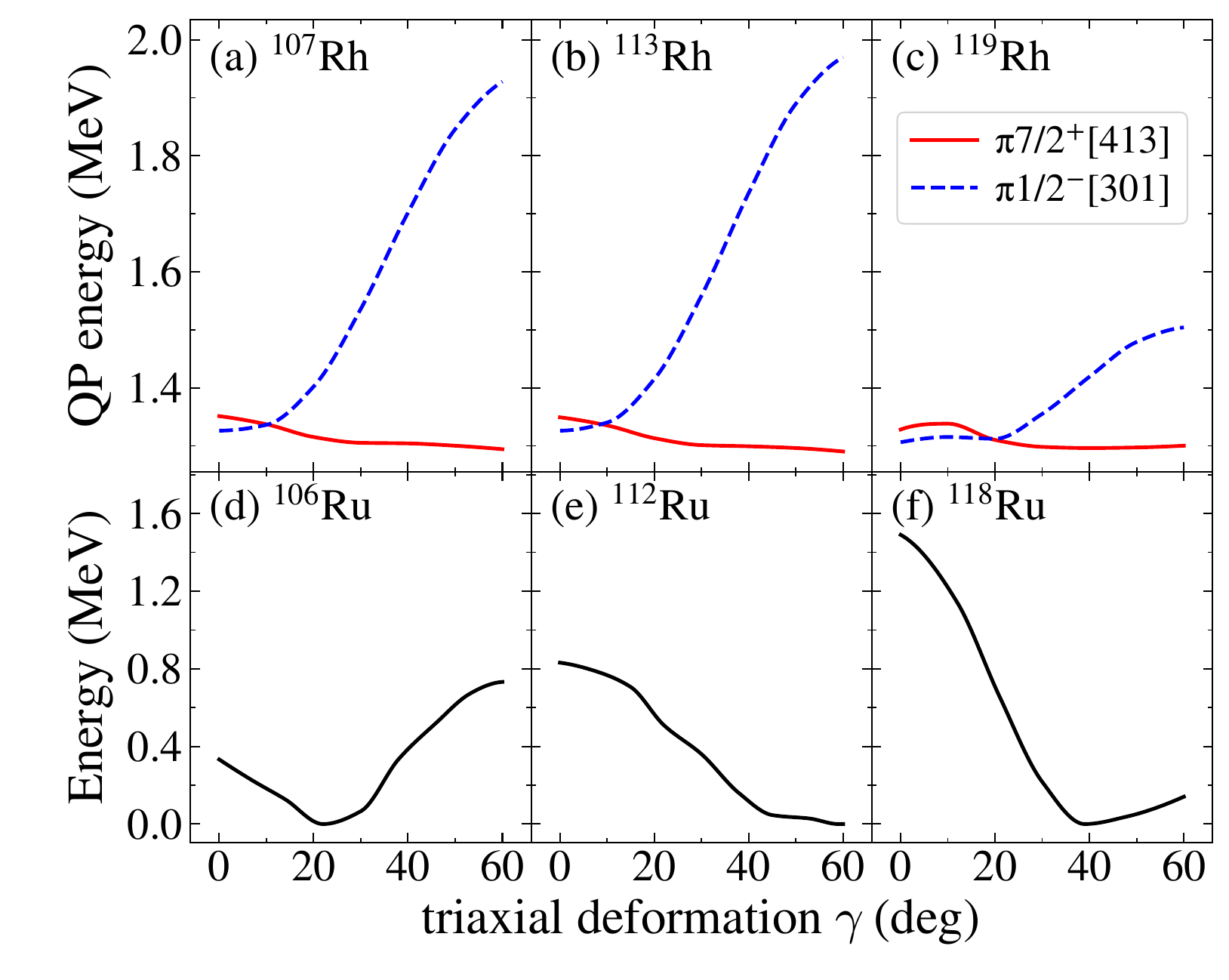}
    \caption{(Color online) Calculated quasi-particle energies of the 
$\pi7/2^{+}[413]$ (red solid lines) and $\pi1/2^{-}[301]$ (blue dashed lines) orbitals in (a) $^{107}$Rh, (b) $^{113}$Rh, and (c) $^{119}$Rh 
as functions of the triaxial deformation parameter $\gamma$. Panels (d)--(f) show the corresponding potential energy curves of the neighboring even--even $^{106}$Ru, $^{112}$Ru, and $^{118}$Ru, respectively. We fix the $\beta_2 = 0.220$ for $^{107,113}$Rh and corresponding Ru core, and $\beta_2 = 0.180$ for $^{119}$Rh and corresponding Ru core, with $\beta_4 =0$. The potential energy of each Ru isotope is normalized to its minimum value.}
    \label{fig2}
\end{figure}

As the neutron number approaches the $N=82$ closed shell, the equilibrium quadrupole deformations of the low-lying positive-parity configurations decrease significantly. In particular, the calculated $\pi7/2^+[413]$ g.s., the $\pi5/2^+[422]$, and the $\pi1/2^+[440]$ configurations in $^{121}\mathrm{Rh}$ all exhibit nearly spherical shapes, with $\beta_2$ values of about $0.026-0.030$. Since all of these 1-quasiproton configurations originate from the $\pi1g_{9/2}$ shell, they would become degenerate in the spherical shape, as shown in Table~\ref{tab2}. In contrast, the present calculation for $^{121}$Rh predicts a $\pi1/2^{-}[301]$ state with $\beta_2=0.130$ and $\gamma_s=36^\circ$, only $157$~keV above the nearly spherical g.s.. This is because the $\pi1/2^-[301]$ configuration arises from the $\pi2p_{1/2}$ orbital below the $\pi1g_{9/2}$ shell~\cite{Bucher2018,Zhang2026} and would access the $Z=45$ Fermi surface at a certain deformation. We thus propose that a weakly deformed $I^{\pi}=1/2^-$ isomeric state would be possibly found at a low excitation energy in $^{121}$Rh. Further experimental investigations on such a negative-parity state are essential to deepen our understanding of shape evolutions and underlying shell structures in the neutron-rich $A\sim 120$ mass region. 

The $I^{\pi}=7/2^+$ g.s. and the $1/2^-$ isomeric state can be described by coupling the unpaired proton in the $\pi7/2^+[413]$ and $\pi1/2^-[301]$ orbitals, respectively, to the neighboring even--even Ru core~\cite{Luo2004,Hagen2018}. To give a deeper insight into the shape evolution of the $7/2^+$ g.s. and the $1/2^-$ state along the nonaxial degree of freedom, figure~\ref{fig2} plots the quasiparticle energies in $^{107,113,119}$Rh and the potential energies of $^{106,112,118}$Ru against $\gamma$ deformation. As qualitative discussions, $\beta_4$ is fixed to zero in all cases. $\beta_2$ is fixed to $0.220$ for $^{107,113}$Rh and $^{106,112}$Ru, while $\beta_2 = 0.180$ for $^{119}$Rh and $^{118}$Ru. The $\pi7/2^+[413]$ quasiparticle energy varies by only 40--60~keV over the full $\gamma$ range, with shallow minima at $\gamma\simeq60^\circ$ in $^{107,113}$Rh and at $\gamma\simeq40^\circ$ in $^{119}$Rh. The $\pi1/2^-[301]$ energy is minimized at $\gamma=0^{\circ}$ in all three nuclei and has nearly the same $\gamma$ dependence in $^{107}$Rh and $^{113}$Rh. The potential energy of $^{106}$Ru is lowest at $\gamma\approx 25^{\circ}$. Coupling the gently oblate-driven $\pi7/2^+[413]$ and steeply prolate-driven $\pi1/2^-[301]$ orbitals to the well-developed triaxial $^{106}$Ru core may help explain why the equilibrium deformation is driven towards $\gamma = 26^{\circ}$ for the $7/2^+$ g.s. and $\gamma = 12^{\circ}$ for the $1/2^-$ state in $^{107}$Rh. Similarly, the oblate $7/2^+$ g.s. and prolate $1/2^-$ state in $^{113}$Rh can be interpreted as the $\pi7/2^+[413]$ and $\pi1/2^-[301]$ unpaired proton coupling to the axial-symmetric oblate $^{112}$Ru. In addition, the greater cost of polarizing the oblate $^{112}$Ru core toward the prolate shape helps explain the higher $1/2^-$ excitation energy in $^{113}$Rh. For $^{119}$Rh, the coupling of the $\gamma \approx 40^{\circ}$ nonaxial-symmetric $^{118}$Ru core and the weakly $\gamma$-dependent $\pi7/2^+[413]$ and $\pi1/2^-[301]$ proton leads to the $\gamma\approx 40^{\circ}$ $7/2^+$ and $1/2^-$ states. The curves in Fig.~\ref{fig2} illustrate qualitatively how the shape-driving tendency of each proton orbital competes with the energy cost of polarizing the Ru core. These curves alone do not determine the excitation energy, which we obtain from the difference between the minima of the two configuration-constrained PES's in Rh.

We also depict the calculated excitation energies, the axial deformation $\beta_2$, and the non-axial deformation $\gamma_s$ for the $\pi1/2^+[440]$ and the $\pi5/2^+[422]$ 1-quasiproton configurations originating from the $\pi1g_{9/2}$ subshell in Fig.~\ref{fig1}. The calculated $\pi1/2^+[440]$ configurations lie at a considerably low energy of about 200 keV in $^{111-119}$Rh, while the $\pi5/2^+[422]$ states lie slightly higher. Both the $\pi1/2^+[440]$ and $\pi5/2^+[422]$ configurations
favor oblate shapes with $\beta_2\simeq0.2$ when $N<76$, with slight deviations from axial symmetry for the latter in $^{117,119}$Rh. Note that the lowest multipolarity allowed for direct decay from the $1/2^+$ bandhead to the $7/2^+$ g.s. is $M3$. The small energy spacing in $^{111-117}$Rh may thus give rise to $1/2^+$ isomeric states, a possibility that awaits experimental investigation. 

\subsection{$\pi1/2^+[431]$ Intruder configuration}

\begin{figure}[t]
    \centering    \includegraphics[width=1\linewidth]{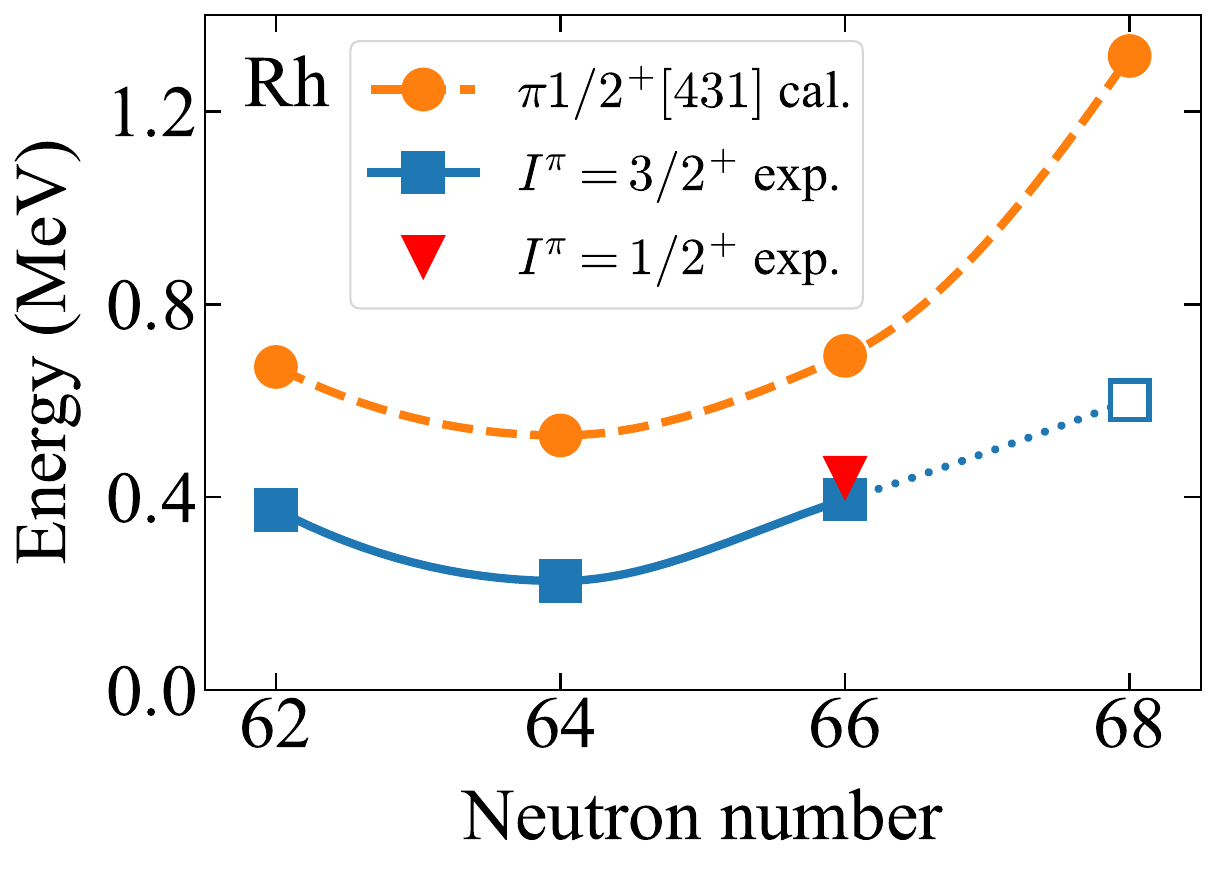}
    \caption{(Color online) Calculated energies of the intruder $\pi1/2^+[431]$ configuration, compared with the observed energies of the $I^{\pi}=3/2^+$ isomeric states~\cite{Blachot2008,Kumar2016,Blachot2009,Blachot2010}. The open square and the dotted line indicate the state in $^{113}\mathrm{Rh}$ with a measured half-life of only 0.66(14) ns, for which the $I^\pi=3/2^{+}$ assignment remains tentative.}
    \label{fig3}
\end{figure}

Another intriguing feature is the intruder configuration across the $Z=50$ shell closure~\cite{Lhersonneau1998,Rogowski1988}. Intruder configurations often exhibit a characteristic “parabolic intrusion,” with their excitation energies decreasing toward midshell and rising again toward the shell closures~\cite{HeydeRMP2011}. This behavior reflects the changing balance between shell-gap costs and correlation-energy gains relative to the normal configurations, which is often regarded as one of the signatures of shape coexistence~\cite{HeydeRMP2011}. Note that the $I^\pi=3/2^+$ isomeric states have been observed in $^{107-113}$Rh~\cite{Lhersonneau1998,Kurpeta2007,Kurpeta2002}, which exemplifies this parabolic trend with its excitation energies reaching a minimum in $^{109}$Rh~\cite{Lhersonneau1998,Rissanen2011}. These metastable states are associated with the $\pi 1/2^+[431]$ configuration originating from the $\pi2d_{5/2}$ orbital above the $Z = 50$ closed shell~\cite{Lhersonneau1998}. Owing to Coriolis coupling, the $3/2^+$ state can become the lowest member of the $\pi1/2^+[431]$ intruder band~\cite{Lhersonneau1998,Rissanen2011}. In $^{113}$Rh, the proposed $(7/2^+)$ member at 786.55~keV also lies below the $(5/2^+)$ member at
834.36~keV, consistent with the same Coriolis decoupling~\cite{Kurpeta2002,Kurpeta2007,Blachot2010}. We present the calculated energies of the $\pi 1/2^+[431]$ intruder configuration for $^{107-113}$Rh in Fig.~\ref{fig3}. As references,  we also plot the experimental data for $I^{\pi}=3/2^+$ isomeric states and the $I^{\pi}=1/2^+$ intruder state in $^{111}$Rh~\cite{Lhersonneau1998,Blachot2009}. The calculated $\pi 1/2^+[431]$ configuration follows well the observed parabolic intrusion of the $I^{\pi}=3/2^+$ isomeric states, although the energies are overestimated. The overestimation may reflect an imperfect balance between the cost of proton excitations across the $Z=50$ shell gap and the energy gained through deformation relative to the normal configurations. This balance is sensitive to both proton and neutron shell effects, whose detailed deformation dependence may not be fully captured by the universal Woods–Saxon parameterization.  

\begin{figure*}[t]
    \centering
    \includegraphics[width=1\linewidth]{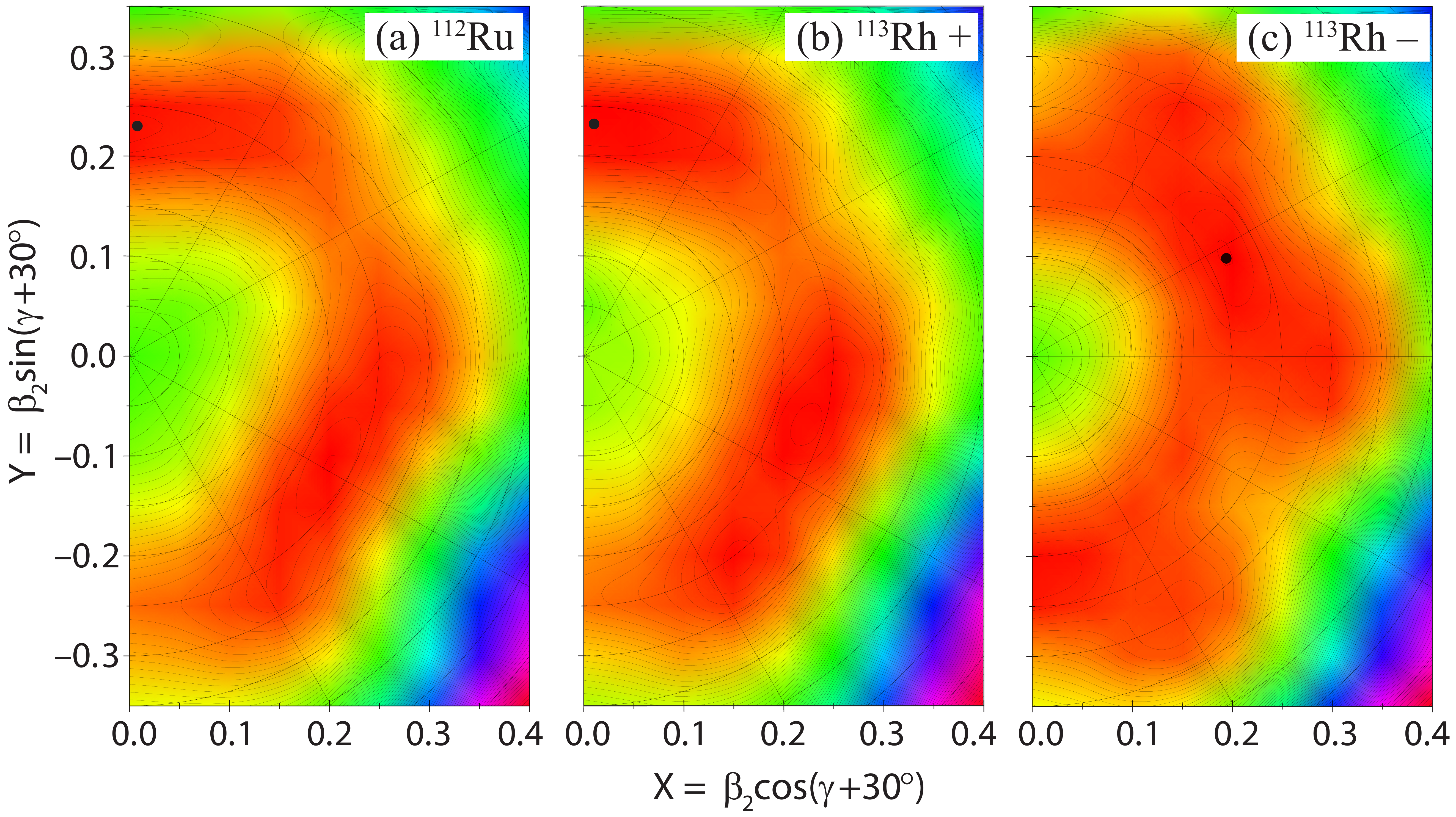}
    \caption{((Color online) Calculated PES of (a) non-blocking even-even $^{112}$Ru, configuration-constrained PES's of $^{113}$Rh adiabatically blocking the (b) positive-parity single-proton level and (c) negative-parity single-proton level that are closest to the proton Fermi surface, respectively. The energy difference between the neighboring contours was 100~keV. The black dots denote the minima of PES’s}
    \label{fig4}
\end{figure*}

The electric quadrupole decay from the $3/2^+$ member of the proposed $\pi1/2^+[431]$ intruder band to the $7/2^+$ g.s. would be $K$ forbidden by one degree in the axial limit. However, the calculated triaxial deformation of the intruder configuration ($\gamma_s\approx20^\circ$) allows $K$ mixing, thereby partially breaking the $K$ selection rule~\cite{WalkerKondev2024}. Alternatively, the intruder configuration has a considerably larger quadrupole deformation $(\beta_2\approx0.30)$ than
the oblate ground state $(\beta_2\approx0.24)$. This is because quadrupole correlation lowers the $\pi1/2^+[431]$ orbital
from above the $Z=50$ shell gap toward the $Z = 45$ Fermi
level, favoring a larger equilibrium $\beta_2$~\cite{Lhersonneau1998}. The difference in equilibrium shapes may reduce the overlap of collective wave functions and contribute substantially to the hindrance of the interband $E2$ transition. Note that the measured $B(E2)$ values for the corresponding $3/2^+\rightarrow7/2^+$ g.s. transitions are only 0.018 and 0.012~W.u. in $^{109}$Rh and $^{111}$Rh, respectively, whereas the $E2$ transitions within the intruder bands are enhanced~\cite{Bucher2018,Kaffrell1987,Lhersonneau1998,Rogowski1990}. These observations support the coexistence of configurations with different quadrupole deformations~\cite{Luo2004}. A similar interpretation was proposed for the hindered $E2$ decay of the intruder state in $^{109}$Rh~\cite{Bucher2018}.

\subsection{Multi-shape coexistence in $^{113}$Rh}

As listed in Table~\ref{tab2}, the calculated deformation of the $\pi7/2^+[413]$ g.s. of $^{113}$Rh is $(\beta_2 = 0.229, \gamma_s = 57^{\circ})$ , whereas the deformation of the $\pi1/2^-[301]$ state is $(\beta_2 = 0.219, \gamma_s = 1^{\circ})$. The $7/2^+$ g.s. and $1/2^-$ low-lying state compresses and elongates the nucleus along its intrinsic symmetry axis in almost the same magnitude, respectively. We thus propose that $^{113}$Rh is the best example of multiple shape coexistence in neutron-rich Rh isotopes.  

In nuclei just below the $Z = 50$ proton shell closure and near the $N = 66$ neutron midshell, competing shape preferences of proton holes
and valence neutrons can give rise to a shallow potential in $\gamma$ direction~\cite{Caprio2005}. Spectroscopic studies of even--even Ru isotopes provide insight into the evolution of the core shape with neutron number~\cite{Esmaylzadeh2022,Heines2026,Soderstrom2013}. Figure~\ref{fig4}(a) shows the calculated PES of the $N=68$ isotone $^{112}$Ru. The potential energy, although favorable for an oblate minimum, maintains significant $\gamma$-softness. This $\gamma$-softness is in accordance with the results given by the macroscopic--microscopic model~\cite{Moller2008}, the Gogny energy density functional~\cite{Heines2026,Nomura2016}, the relativistic density functional theory~\cite{Abusara2017,Wang2024}, and the interacting boson model~\cite{Nomura2016}. 

The direction of core polarization depends on the blocked orbital. For each parity in $^{113}$Rh we
block the proton level closest to the Fermi surface at each deformation mesh $(\beta_2,\gamma,\beta_4)$, referred to as ``adiabatic blocking''. As shown in Fig.~\ref{fig4}(b), the positive-parity minimum of $^{113}$Rh stays close to the oblate minimum of the calculated core. In contrast, panel (c) of Fig.~\ref{fig4} shows that blocking an unpaired proton on negative parity orbitals moves the PES minimum to the prolate deformation. In this shallow valley, the direction of polarization follows the $\gamma$ dependence of the blocked levels.

\begin{figure}[t]
    \centering
    \includegraphics[width=1\linewidth]{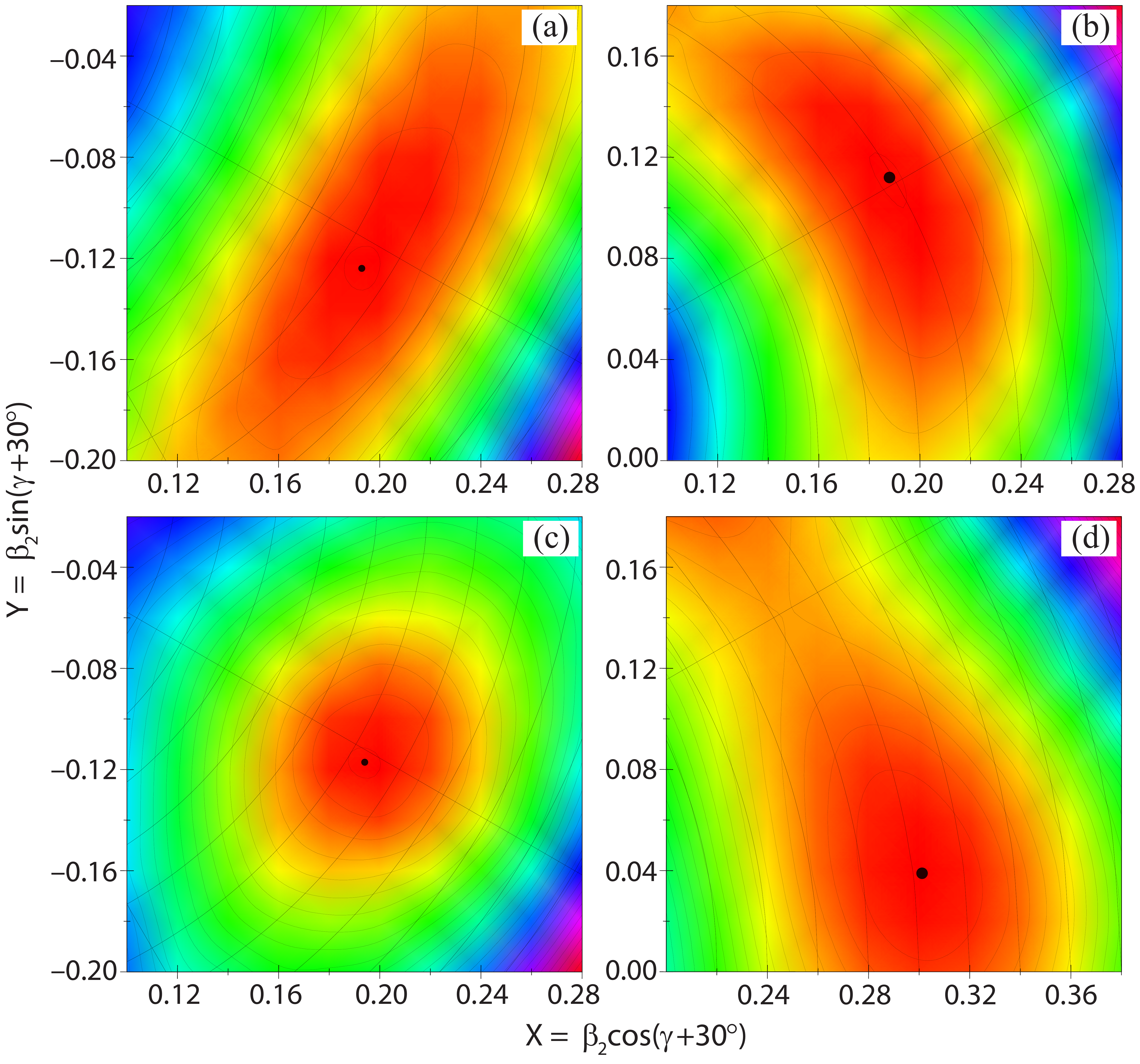}
    \caption{(Color online) Calculated configuration-constrained PES’s for $^{113}$Rh obtained with diabatically blocked (a) the $\pi7/2^{+}[413]$ orbital, (b) the $\pi1/2^{-}[301]$ orbital, (c) the $\pi1/2^{+}[440]$ orbital, and (d) the $\pi1/2^{+}[431]$ orbit. The energy difference between the neighboring contours was 100~keV. The black dots denote the minima of PES’s.}
    \label{fig5}
\end{figure}

Adiabatic blocking allows for switching between single-particle orbitals at a level crossing near the Fermi surface. In contrast, diabatic blocking tracks the chosen orbital by its average Nilsson numbers~\cite{Dobaczewski2000,Xu1998}, and hence each one-quasiproton configuration can be strictly followed to its own minimum. Figure~\ref{fig5} illustrates the configuration-constrained PES for four differently-shaped 1-quasiproton configurations with diabatic blocking. The minima in Figs.~\ref{fig4}(b) and~\ref{fig5}(a) lie near equivalent
oblate axes at $\gamma\simeq-60^\circ$ (equivalent to $\gamma_{\mathrm{s}}=60^\circ$). The $\pi7/2^{+}[413]$ ground-state configuration and the $\pi1/2^{+}[440]$ configuration at 197~keV both have oblate minima
[Fig.~\ref{fig5} (a) and (c)]. Note that the contours extend much further in the $\gamma$ direction around the $\pi7/2^{+}[413]$ than
around the $\pi1/2^{+}[440]$ configuration, indicating that the $\pi1/2^+[440]$ minimum is stiffer against nonaxial deformation.

The difference may reflect the coupling of orbitals within the same $j$ shell. In a single-$j$ model, the nonaxial quadrupole field couples states with $\Delta\Omega=\pm2$~\cite{MeyerTerVehn1975,ChenFrauendorf2024}. For an oblate shape, states with larger $|\Omega|$ lie lower in energy. Within the $g_{9/2}$ subshell, the $\Omega=1/2$ state couples to two lower-lying states, $\Omega=-3/2$ and $5/2$. The $\Omega=7/2$ state couples only to the higher-lying $\Omega=3/2$ state.
For small departures from axial symmetry, level repulsion thus
tends to raise the $\Omega=1/2$ level and lower the $\Omega=7/2$
level.

In addition to these oblate states, the $\pi1/2^-[301]$ configuration has a nearly prolate minimum at
$(\beta_2,\gamma_{\mathrm{s}})=(0.219,1^\circ)$, as seen in  Fig.~\ref{fig5}(b). Fig.~\ref{fig5}(d) shows that the PES minimum for the $\pi1/2^+[431]$ configuration appears in a more strongly deformed triaxial shape with $(\beta_2,\gamma_{\mathrm{s}})=(0.303,22^\circ)$. Both configurations, albeit with distinct $\gamma$ deformation, show substantial $\gamma$-softness. 

The predicted \textit{prolate--oblate--triaxial} shape coexistence in $^{113}$Rh awaits further experimental verification. A 666-keV level has been tentatively assigned to be the $(1/2^-)$ state~\cite{Blachot2010,Kurpeta2007}. However, Kurpeta \textit{et al.}~\cite{Kurpeta2007} also considered the possibility that the 666-keV level is the missing $1/2^+$ member of the intruder band. A firm $1/2^-$ assignment of the 666-keV level and the identification of its rotational band would allow further tests of the predicted deformation. Intraband $B(E2)$ values would constrain the magnitude of the deformation, while negative spectroscopic quadrupole moments of the $3/2^-$ and $5/2^-$ members would favor a prolate shape in the axial strong-coupling limit. For the tentatively assigned 600.72-keV $(3/2^+)$ level, the measured half-life is 0.66(14)~ns~\cite{Kurpeta2002,Blachot2010}. The relative $\gamma$-ray intensities for decay to the ground state and to the 263.21-keV $(3/2^+)$ level are 14(3) and 100(20), respectively~\cite{Blachot2010}. Assuming that these two branches
exhaust the decay and neglecting internal conversion, we obtain
a ground-state branching fraction of $14/(14+100)\simeq0.12$.
For a pure $E2$ ground-state branch this gives
$$
 B(E2;\,(3/2^+)_{\mathrm{intr}}\to(7/2^+)_{\mathrm{g.s.}})
 \simeq 0.04~\mathrm{W.u.}
$$
This value is of the same order as the interband strengths
in $^{109,111}$Rh. If the proposed assignments hold, the 185.82-keV transition from the 786.55-keV $(7/2^+)$ level to the 600.72-keV level connects two members of the same band~\cite{Blachot2010,Kurpeta2007}.
A lifetime measurement of the 786.55-keV level would test whether the weak ground-state branch is accompanied by an enhanced intraband $E2$ transition, as in $^{109}$Rh.

\section{Summary}
\label{sec:summary}

We have used the configuration-constrained PES method to study
low-lying one-quasiproton states in odd-$A$ Rh isotopes from
$^{107}$Rh to $^{121}$Rh. The calculated ground-state shape
changes from triaxial to oblate and back to triaxial before
becoming nearly spherical in $^{121}$Rh. This evolution takes
place within the $\pi7/2^+[413]$ configuration.

The calculated $1/2^-$ excitation energies reproduce well the observed rise and fall with neutron number.
The $1/2^-$ isomers in $^{107}$Rh and $^{119}$Rh lie at nearly the same excitation energy, although the two cores respond differently to the unpaired proton. In $^{107}$Rh, the $\pi1/2^-[301]$ proton readily polarizes the triaxial $^{106}$Ru core toward a prolate shape. In $^{119}$Rh, the same orbital has a much weaker prolate-driving tendency, and both the $1/2^-$ and $7/2^+$ states have nearly the same triaxiality as the $^{118}$Ru core. The greater cost of polarizing the oblate $^{112}$Ru core towards a prolate shape helps explain the higher $1/2^-$ excitation energy calculated for $^{113}$Rh.

In $^{107-113}$Rh, the $\pi1/2^+[431]$ intruder configuration
retains a triaxial shape with $\beta_2\simeq0.30$ as its excitation energy passes through a minimum in $^{109}$Rh. Although triaxiality allows $K$ mixing, the difference in deformation between the intruder band and the ground state may hinder the $3/2^+\to7/2^+$ decays in $^{109,111}$Rh. An enhanced $B(E2)$ value for the 185.82-keV transition in $^{113}$Rh would support the proposed assignment of the 600.72-keV $(3/2^+)$ level to the intruder band.

Finally, we propose $^{113}$Rh as the best example of shape coexistence in odd-$A$ Rh isotopes. The $\pi7/2^+[413]$ and $\pi1/2^-[301]$ minima differ by only 0.010 in $\beta_2$ but by $56^\circ$
in $\gamma_{\mathrm{s}}$. Prolate--oblate coexistence may thus arise when two proton orbitals below the $Z=50$ shell gap polarize the same $\gamma$-soft core distinctly. The
$\pi1/2^+[431]$ intruder from above the $Z = 50$ gap favors a third,
more strongly deformed triaxial shape.

\end{document}